# Finishing Is Not Learning: Massive Personalized Learning as a Loop Between Learner, Teacher, and AI

Xianjun Sam Zheng[1], Wen Li[2], Hong Li[3], Ailing Xing[3], Hua Shu[3]

[1]Human-Centered AI Lab, Faculty of Psychology, Beijing Normal University

[2]Office of Scientific Research, Beijing Normal University

[3]Faculty of Psychology, Beijing Normal University

Preprint, December 29, 2026. Correspondence: sam.zheng@bnu.edu.cn

**Abstract**

Online courses, recommendation feeds, and AI chatbots can each reach millions of learners. Each also has its own sign of success: a lesson watched, another video played, a homework problem answered. None of these shows that anyone has learned. We argue that two things are missing from what such systems optimize: a destination, which a teacher sets, and a check made after the help is gone. Massive Personalized Learning (MPL) builds both into a working method: a learner model estimates what a student can do alone and with help, a teacher model holds the goals, and AI finds the next step between them. We formalized MPL, implemented it, and tested its parts in four studies. In public tutoring logs, students solved a later problem alone 74% of the time after solving one alone and 47% of the time after being shown the answer; for the same learner and skill the gap was 9 points. An unaided check on a later day separated students who would succeed next time from those who would not almost twice as well as one on the same day. One passage per format was too little to identify a child’s best format. In simulated classrooms, policies that knew the teacher’s goals gained more on those goals and less elsewhere. Our own selection formula did not earn its complexity: once given the same goals, a one-line rule, practice the most important item the student is least likely to know, beat it under four of five assumed laws of learning. No study here measured learning in classrooms. What the evidence supports is the destination, the learner estimate, and the delayed check, and these can be built into recommenders and AI tutors now. An interactive demonstration is available at https://www.mplai.org.

**Keywords:** human–AI interaction; personalized learning; recommender systems; teacher–AI collaboration; adaptive testing; zone of proximal development; generative AI; reading

## 1. Introduction

Aguo is eight years old and in second grade. Consider three of her evenings.

On Monday she watches a recorded reading lesson. The teacher on the screen is excellent. In the first minute there are two characters Aguo does not know, and the lesson moves on without her. She watches to the end. The platform marks the lesson *complete*.

On Tuesday she picks up her mother’s phone and opens a video app. No one has told it anything about her, yet within minutes it seems to know what makes her stay. One clip follows another. Two hours later the app has recorded dozens of videos, most of them *complete*.

On Wednesday she has a passage to read and five questions to answer. She asks a chatbot. It is patient and friendly, and every answer it gives is right. Her homework is *complete*. On Thursday morning the teacher hands out a new passage with the same kind of questions, and Aguo cannot do them.

Three systems served her, and each recorded a success. Not one of them could say whether she can now read anything that she could not read on Sunday.

Aguo is fictional. Each evening is patterned on published findings that we review below, most of them from older learners. Her teacher is the missing person in all three. The teacher knows what Aguo should be working toward: she reads the words on the page but does not yet infer what the page leaves out. What the teacher does not have is time, because there are more than forty other children in the room.

## 1.1 An old idea that did not scale

The idea that teaching should fit the student is very old. In the *Analects*, two students ask Confucius the same question: on hearing what is right, should I act on it at once? He tells Zilu to consult his father and elder brothers first. He tells Ran You to act at once. A third student, puzzled, asks why the same question received two answers. Ran You holds back, Confucius explains, so I urged him on; Zilu has the drive of two, so I held him back (Confucius, 2003, 11.22). Later scholars gave this a name, *yin cai shi jiao* (因材施教): teach according to the student.

The story contains everything the idea needs. Confucius knows where each student stands. He knows where he wants each of them to go. And he gives each a different next step. It also shows why the idea is hard to spread, since it depends on a teacher who knows every student well.

Mass schooling made a different bargain. To teach everyone, it sorted children by age, set one curriculum, and moved each class along together. That form has proved remarkably stable (Tyack & Tobin, 1994), and it made schooling possible for almost everyone. Its price is that the lesson is aimed at a student who may not be in the room. When members of our team first visited Liangshan, a mountainous Yi region in southwest China, in early 2020, one kindergarten class had eighty children. Many children there speak mainly Yi at home and meet Mandarin at school. Their teachers do not need to be told that children differ. They need a way to act on it eighty times a day.

Doing so is worth the trouble. Human tutoring and good intelligent tutoring systems both produce sizable gains (Kulik & Fletcher, 2016; Ma et al., 2014; VanLehn, 2011), although not the two standard deviations that Bloom (1984) reported. In India, a program that taught each student at his or her actual level, rather than at the level of the grade, raised mathematics scores by 0.37 standard deviations in four and a half months; absolute gains were similar across students, so the weakest gained the most in relative terms (Muralidharan et al., 2019). Grouping children by what they can already do has also been carried into government schools, with considerable effort (Banerjee et al., 2017). China has now made personalized teaching at scale a national aim (CPC Central Committee and State Council, 2025). The question is no longer whether to teach according to the student but how to do it for very many students.

## 1.2 Three attempts at scale

Technology has offered three answers. Each solved a real problem and left another behind.

**Courses scaled content.** In the fall of 2011 Stanford opened a course on artificial intelligence to anyone with a connection. About 160,000 people registered, and about 20,000, from 190 countries, finished (Rodriguez, 2012). Both numbers were astonishing. The first showed how many people wanted to learn, and the second showed how many a single path would lose. As massive open online courses (MOOCs) spread, learners were found to disengage in several distinct ways (Kizilcec et al., 2013), participation favored people from more affluent neighborhoods (Hansen & Reich, 2015), and providers turned toward paid degrees (Reich & Ruipérez-Valiente, 2019). Researchers then tried to help students finish by adding brief psychological interventions. Across 247 courses and a quarter of a million students, the effects were far smaller than in the first trials (Kizilcec et al., 2020). The course reached everyone, but it could not see anyone.

**Feeds scaled choice.** Recommendation systems can see people very well. Collaborative filtering learned to predict what one person will like from what similar people liked (Koren et al., 2009; Resnick et al., 1994). YouTube’s engineers described a ranking model trained on expected watch time instead of clicks, since clicks rewarded misleading titles (Covington et al., 2016). TikTok goes further: its feed begins to infer interests from signals such as how long a person stays on each video, before that person has followed anyone (Kaplan et al., 2026). This is personalization at a scale no school has approached, and it works. When Facebook and Instagram users were moved to a feed in simple time order, they spent much less time there (Guess et al., 2023).

The question is what it works *for*. What people do in the moment is an imperfect guide to what they want (Kleinberg et al., 2023; Milli et al., 2021). In one preregistered audit, users did not prefer the political posts that an engagement-based ranking had chosen for them (Milli et al., 2025), and a model fitted to one experiment attributed 31% of social media use to problems of self-control (Allcott et al., 2022). A learner has an even harder time than a viewer, because what is good for learning often feels worse. Students in active physics classes learned more than those in polished lectures but believed that they had learned less (Deslauriers et al., 2019). A system trained on what learners enjoy finishing might well have chosen the lecture. When a children’s reading app introduced personalized recommendations, use of the personalized section rose by about 60% and use of the app by about 14% (Agrawal et al., 2022). Whether the children read any better was not part of the study.

**Chatbots scaled help.** Generative AI added what courses and feeds lacked, an answer to any question at any hour. The clearest warning comes from a field experiment with nearly a thousand high school students (Bastani et al., 2025). Access to a standard chatbot raised their practice grades by 48%. When it was taken away, they scored 17% lower than students who had never had it. A version with safeguards designed for learning raised practice grades by 127% and largely avoided the harm, though it did not produce a gain on the unaided test either. Similar gaps between performing with AI and performing alone have since appeared in mathematics, reading, and reasoning tasks (Liu et al., 2026; Wu et al., 2026). In a study of writing, students who worked with ChatGPT improved their essays more than others did but showed no advantage in knowledge or transfer (Fan et al., 2024).

Making the chatbot a better tutor is part of the solution, and good designs can work well (Kestin et al., 2025; LearnLM Team et al., 2025). It is not the whole solution. In a two-year trial in 18 middle schools, an AI tutor was configured to coach and not to give answers. The program produced small gains, similar to those of the same practice platform without AI, and the median student wrote to the tutor on only a third of practice days (Oreopoulos & Low, 2026). A tutor that waits to be asked depends on students to know what they need.

**Tutoring systems came closest.** A fourth tradition has worked on this problem for decades, at smaller scale. Intelligent tutoring systems trace what a student knows, skill by skill, and hold the student at a skill until it is mastered (Corbett & Anderson, 1995). Researchers in this tradition have long studied when to give help and when to withhold it (Koedinger & Aleven, 2007). ASSISTments, the platform whose logs we use in Study 1, has since 2012 offered a system that retests skills days or weeks after mastery and assigns relearning when a student fails (Y. Wang & Heffernan, 2014). The check after the help is gone is therefore not our invention. What has not happened is its adoption: the recommenders and chatbots that now reach most learners do not optimize it, and usually do not measure it.

### 1.3 What is missing

Table 1 sets these systems side by side in their usual form; there are exceptions to every row. Each knows something that Confucius knew, and none knows all of it. The course has a destination but does not know the student. The feed knows the student, or at least the student’s habits, but has no destination. The chatbot can help with the step in front of it but knows neither where the step leads nor whether the student could take it alone.

**Table 1**

*What each system scales, and what it cannot see*

| | What it scales | What it knows about Aguo | What it counts as success | What it cannot see |
|---|---|---|---|---|
| Online course | content | her position in the course | the lesson was finished | where she got lost |
| Engagement feed | choice | what keeps her watching | she stayed | where she should be going |
| AI chatbot | help | what she just asked | the question was answered | whether she can do it alone |
| Tutoring system | practice | which skills she has mastered | the skill was mastered, usually in the same sitting | what her teacher wants most this month, unless someone builds it in |
| **MPL** | the next step | what she can do alone and with help, and what her teacher wants for her | she did it alone, on a later day | whether it works in a classroom; that needs a trial (Section 10.5) |

Learning scientists have long separated performance during practice from learning that lasts (Soderstrom & Bjork, 2015), and the distinction has become urgent now that a machine can supply the performance (Yan et al., 2025). An MIT committee recently described an “illusion of learning” among students who use AI (Massachusetts Institute of Technology, 2026). *Finishing* is the form this illusion takes in software. It is easy to log, it goes up when a product improves, and it can go up while learning goes down.

Two things would break the illusion. One is a **destination** that comes from outside the learner’s clicks: a goal, set by someone who is responsible for the student. The other is a **check** that comes after the help is gone. Both are ordinary parts of good teaching, and formative assessment has rested on them for decades (Black & Wiliam, 1998). For an AI researcher they translate into two changes: put someone else’s goal inside the objective function, and evaluate on what the learner does later without the system. Neither is part of the objective that recommenders and chatbots usually optimize.

## 1.4 Massive Personalized Learning

We propose a method that makes them part of it. **Massive Personalized Learning (MPL)** connects two models. A *learner model* says what this student can do alone, what the student can do with help, and how sure we are. A *teacher model* says what the student is working toward, under which classroom conditions, and what the teacher decided when they disagreed with the machine. AI works between them. It finds a step that is within the student’s reach and leads toward the teacher’s goal, offers it in a suitable form, and later checks whether the student can manage without help. What MPL scales is the choice of the next step.

Figure 1 shows the difference this makes. We gave one child’s estimated ability and the same sixteen reading activities to several selection rules. A rule that seeks engagement picks a character she already knows. An adaptive test picks the item that will tell it most about her. MPL *without* a teacher’s goal picks exactly the same item as the test. Once her teacher says that inference is what matters now, MPL picks an activity she would probably fail alone and would probably manage with help: predicting what happens next in a story. The algorithm is the same in the last two cases. What changed is that it was told where she is going.

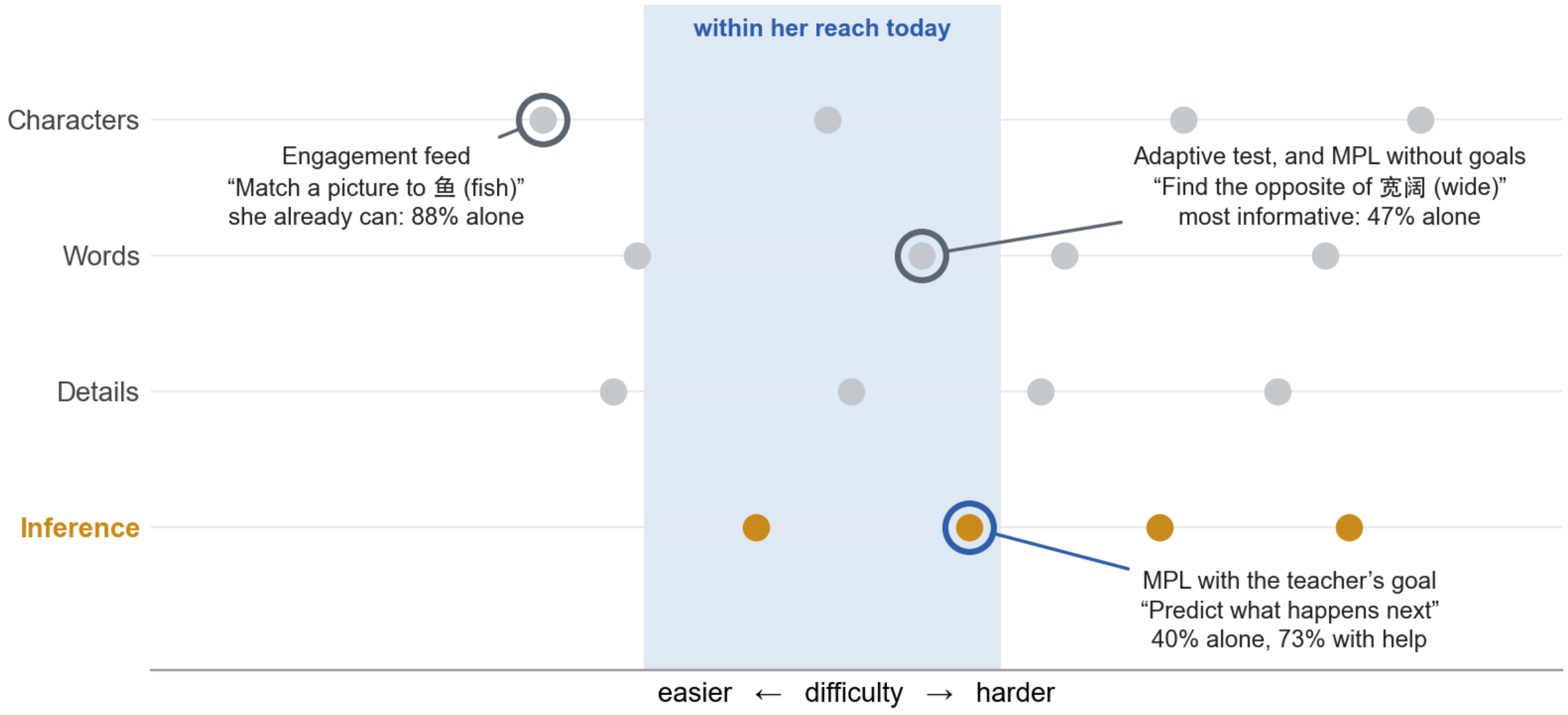

**Figure 1.** *One child, sixteen activities, three different next steps.* Dots are fictional reading activities, arranged by objective and difficulty. The shaded band contains activities that the child is unlikely to do reliably alone but can probably do with help (Section 3.2). Choices were computed with the MPL kernel for an illustrative ability of −0.3; difficulties are illustrative.

This article makes three contributions.

1. **An argument.** Personalization at scale has optimized signs of finishing. For learning, it needs a destination set by a teacher and a check made without help.
2. **A method that can be used.** We specify MPL from measurement to mastery decision, implement it as a kernel that other systems can connect to, and describe how a school or a developer would start (Section 10). The kernel makes no recommendation until a goal has been set.
3. **Tests that could have failed, some of which did.** Four studies examine the parts of the loop. They support recording help, checking on a later day, and putting goals into the selection rule. They do not support several ideas that we started with, including collaborative filtering for estimating competence, a hard zone of proximal development, and our own scoring formula, which a much simpler rule outperformed.

We have not yet shown that MPL improves learning in classrooms. That requires a field trial, and we say in advance what result would lead us to abandon the claim.

## 2. Related Work

### 2.1 Human–AI interaction: better together, or only while together?

Research on human–AI interaction has mostly asked whether a person and an AI do better together than either does alone. Often they do not. Across 106 experiments, human–AI combinations performed worse on average than the better of the two (Vaccaro et al., 2024). People tend to accept AI suggestions even when these are wrong, and explanations do not reliably help; designs that make people think before they see the answer reduce this overreliance, though people like them less (Buçinca et al., 2021). Knowledge workers who trust generative AI more report less critical thinking (Lee et al., 2025), and students who researched a scientific question with ChatGPT felt less mental effort than those who used a search engine but reasoned less well (Stadler et al., 2024).

Learning changes the question. In most work, the quality of the joint product is what matters. In education the product is only a means, and what matters is what the person can do when the partnership ends. A system that is an excellent partner by the first standard can be a poor one by the second. MPL adopts the second standard throughout: success alone, later, is the outcome that the system pursues, the evidence it trusts, and the condition for mastery.

## 2.2 Measurement and recommendation answer different questions

Item response theory (IRT) places learners and items on one scale and models the probability of success as a function of their distance (Lord, 2012). Computerized adaptive testing uses that scale to pick the item that is most informative for this person (Chang, 2015; Weiss & Kingsbury, 1984; see Zhuang et al., 2024 for a recent survey). Its question is *where is this learner?* It is not designed to teach. The most informative item is one the learner gets right about half the time. Content constraints can be imposed on such tests (van der Linden & Reese, 1998), but they balance what is measured and do not say what is worth learning next.

Collaborative filtering asks *what did people like this one do?* It can find structure that no one labeled, but its factors have no guaranteed meaning, and it inherits whatever signal it is trained on. The two traditions have been joined before: collaborative filtering has been linked to multidimensional IRT (Bergner et al., 2022), used to trace knowledge (Vie & Kashima, 2019), and used to choose items in adaptive tests (Xiao & Bulut, 2022).

A third line treats instruction as sequential decision making. It goes back at least to Atkinson’s work on optimizing vocabulary learning (1972) and now includes latent-factor and reinforcement-learning approaches (Chen et al., 2017; Reddy et al., 2016; Tang et al., 2018). A review found that data-driven sequencing has had mixed success and has worked best when constrained by theories of learning (Doroudi et al., 2019). One recent comparison, with about 5,700 learners, repeats our opening story in miniature: collaborative filtering kept learners longest, while a fixed expert path gave the highest mastery (Askarbekuly et al., 2025). The comparison lasted two weeks and scored mastery inside the app.

A fourth line models knowledge over time. Knowledge tracing estimates mastery of each skill from a sequence of first attempts (Corbett & Anderson, 1995). On the platform we study, Wang and Heffernan showed in 2011 that the hints and attempts used on one problem predict the next and improve such models: the next answer was correct about 74% of the time after a problem solved with one attempt and no hints, and 39–48% after all hints had been used (Y. Wang & Heffernan, 2011). Models of forgetting schedule reviews for millions of language learners (Settles & Meeder, 2016). Study 1 builds directly on this work.

## 2.3 Within reach: the zone of proximal development

Vygotsky (1978) defined the zone as the distance between what a child can do alone and what the child can do with guidance. Two ideas follow. The zone is defined by *two* performances, so a single target success rate does not capture it. And it moves: what needs help today should be done alone tomorrow. Dynamic assessment builds on the first idea by measuring performance with graded help (Grigorenko & Sternberg, 1998); such measures predict Chinese character reading (Su et al., 2023). Scaffolding builds on the second: help is contingent, and it fades (van de Pol et al., 2010; Wood et al., 1976; Wood & Wood, 1996). The zone has been operationalized in adaptive systems before (Clement et al., 2013; Murray & Arroyo, 2002; Vainas et al., 2019). Related work looks for a single optimal success rate, with .85 derived for a class of gradient-based learners (R. C. Wilson et al., 2019) and .75 used in a large practice system (Klinkenberg et al., 2011). We treat such numbers as parameters to be tested. What we formalize below borrows from Vygotsky and is narrower than his idea. For him, two children with the same independent performance could have different zones, and help was a social process. Our zone is a band of assisted success.

### 2.4 Teachers in the loop

Teachers who receive real-time information from a tutoring system can help students learn more (Holstein et al., 2018). In a trial with 900 tutors, those who received AI suggestions had students who were 4 percentage points more likely to master a topic, and students of the lower-rated tutors gained the most; mastery was judged at the end of the session, not later (R. E. Wang et al., 2024). Frameworks describe how teachers and AI might share the work of adaptation (Holstein et al., 2020; Holstein & Aleven, 2022; Molenaar, 2022), people are more willing to use an imperfect algorithm if they can adjust it (Dietvorst et al., 2018), and the right division of labor differs by function (Parasuraman et al., 2000).

Yet newer systems based on large language models, which can plan learning paths and converse (Xu et al., 2026; Zhao et al., 2026), often leave the teacher out or ask only for approval, and what teachers should do in the loop remains an open question (C. Walkington et al., 2026). Approval is a weak role. A person who must approve dozens of suggestions a day may soon approve all of them. In MPL the teacher acts *before* the recommendation, by setting the goal it must serve.

### 2.5 Form serves the goal

Personalization can change the *content* of an activity or its *form*: text, audio, both, dialogue, a familiar context. It is tempting to match form to a “learning style,” but the evidence does not support this (Pashler et al., 2008). What is supported is narrower. Verbal and visual codes can complement each other (Clark & Paivio, 1991), working memory has separate limited stores for each (Baddeley, 2012), and multimedia design should direct attention and reduce unnecessary load (Mayer & Moreno, 2003). Presenting words in two modes can help or hinder depending on conditions (Adesope & Nesbit, 2012; Ginns, 2005); for reading while listening the average benefit is small, and close to zero when readers control the pace (Clinton-Lisell, 2023). Contexts drawn from students’ interests can help some of them (C. A. Walkington, 2013). Packaging has a cost of its own: people remembered less from a set of short videos than from one longer video (Wei et al., 2026). We therefore let form follow the goal, and only then let it follow what the learner tends to finish.

### 2.6 What is new here

Most components of MPL are established, and we rely on that. Mastery criteria, delayed retesting under teacher control, help-aware learner models and constrained item selection all exist, several of them on the platform we analyze. To our knowledge, what has not been specified before is a single interface that joins them around an explicit teacher model and that a recommender or an AI agent can call. In that path, teacher goals enter the selection formula as weights, classroom conditions enter as constraints, teacher disagreements are recorded as data, and one criterion, unaided success on a later day, runs from beginning to end.

## 3. The MPL Loop

One pass of the loop, for Aguo, goes like this. From a handful of answers the system estimates where she is and how sure it is. Her teacher has marked *inference* as the main goal for the month and *details* as a secondary one. Among activities within her reach, the system proposes “Predict what happens next,” with a reason (she has about a 40% chance alone and 73% with help, and it serves the main goal) and two alternatives. The teacher can accept it, replace it, or veto it. Aguo tries alone first. If she needs a hint, she gets one, and the hint is recorded. A few days later the same skill comes back without help. Only if she succeeds then does it count as mastered. Figure 2 shows the parts, and the rest of this section makes them precise.

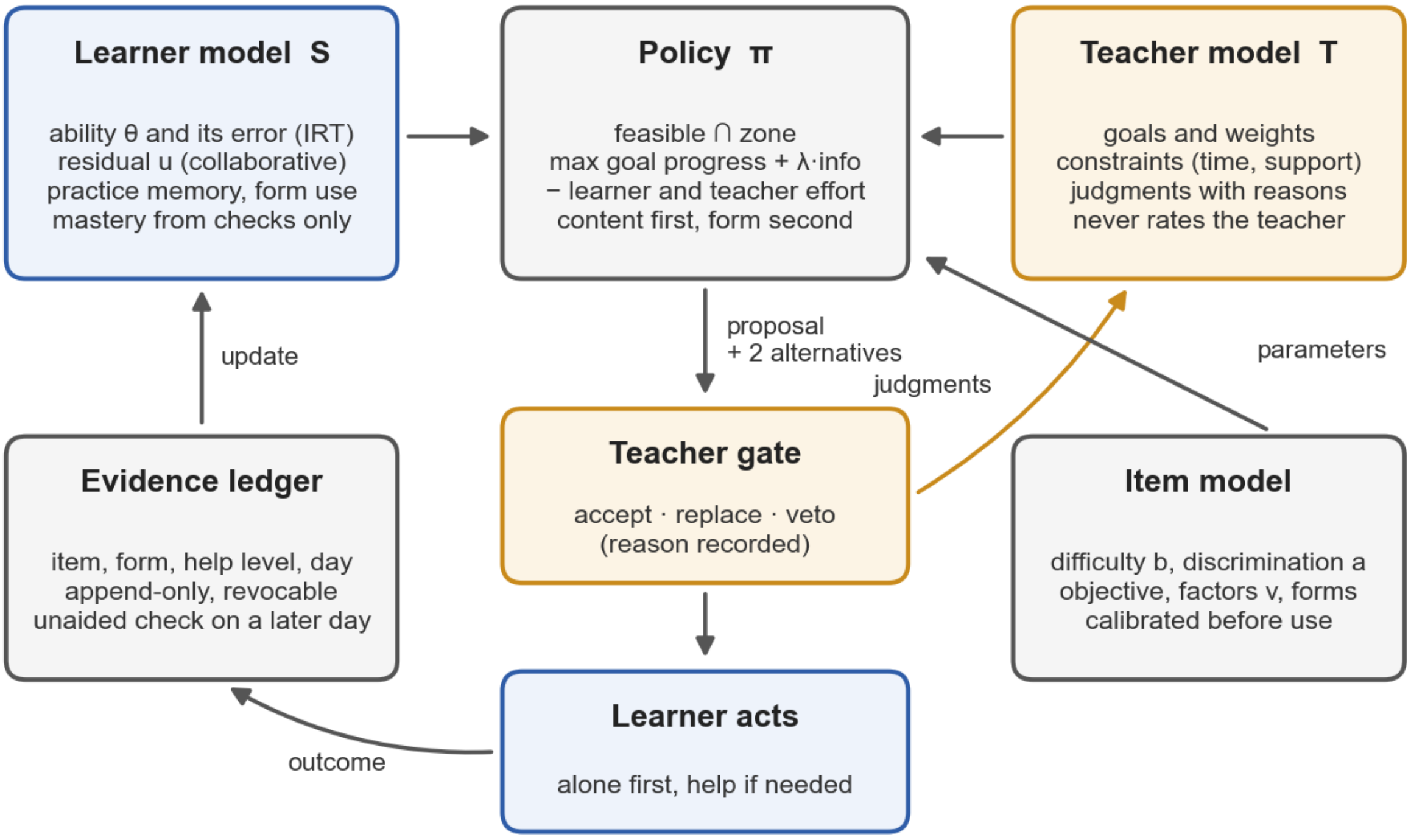

**Figure 2.** *The MPL loop.* Blue: learner side. Gold: teacher side. Arrows are data flows in the implementation.

### 3.1 Objects

Let $s$ index learners, $i$ content items, $m$ presentation forms and $h \in \{0, \ldots, H\}$ levels of help, with $h = 0$ meaning no help. An action is $x = (i, m, h)$.

**Item model.** Each item has a discrimination $a_i > 0$, a difficulty $b_i$, an objective $o(i)$ in the curriculum, and optionally a factor vector $\mathbf{v}_i$. Items without calibrated parameters are rejected.

**Learner model.** $S = (\theta, \sigma, \mathbf{u}, \mathbf{d}, E, M)$: ability and its posterior standard deviation, a vector of collaborative factors, item-level practice memory $d_i$, completion counts by form, and the set of mastered items. The probability of success is

$$P_h(s, i) = \text{logit}^{-1}[a_i(\theta_s - b_i) + r_{si} + \eta_h], \qquad r_{si} = \mathbf{u}_s^\top \mathbf{v}_i + d_{si}, \quad \eta_0 = 0.$$

The first term is measurement: a common scale on which learners and content can be compared. The second is what measurement misses: patterns shared with similar learners, and what this learner has recently practiced. Help shifts the logit by $\eta_h$, which makes assisted performance part of the same model.

**Teacher model.** The teacher model is where the destination lives. $T = (\mathbf{w}, C, J)$. The weights $w_o \geq 0$ state how much each objective matters now; they start from the curriculum standard and are edited by the teacher. $C$ holds constraints: minutes available, whether an adult can help, excluded content. $J$ is the log of judgments, each *accept*, *replace* or *veto* with a reason. The model describes what the teacher wants. It does not score or classify the teacher, and $J$ is private to them.

### 3.2 The zone as a set

“Within reach” has to mean something a program can compute. We define the zone by two conditions, *not yet alone* and *possible with help*:

$$Z(s) = \{\, i\colon\ P_0(s, i) \leq \tau_{\text{alone}} \ \text{ and } \ P_H(s, i) \geq \tau_{\text{help}} \,\}.$$

**Proposition 1 (the zone is an interval that moves with the learner).** Under the model above, for given $a$ and $r$, item $i$ is in $Z(s)$ if and only if

$$\theta_s + \frac{r - \operatorname{logit} \tau_{\text{alone}}}{a} \;\leq\; b_i \;\leq\; \theta_s + \frac{r + \eta_H - \operatorname{logit} \tau_{\text{help}}}{a}.$$

*The interval shifts one for one with* $\theta_s$*, and it is empty exactly when* $\eta_H < \operatorname{logit} \tau_{\text{help}} - \operatorname{logit} \tau_{\text{alone}}$.

*Proof.* Success probability is strictly decreasing in $b_i$. Solving each inequality for $b_i$ gives the two endpoints; subtracting them gives the condition. ∎

Two cautions follow. Because our help threshold is lower than our alone threshold, the interval is not empty even when help adds nothing; items that a learner already solves alone 70–80% of the time count as inside. And $\eta_h$ is the same for everyone in the current kernel, whereas dynamic assessment exists because children respond differently to help. Estimating a personal $\eta$ from graded prompts is the natural extension.

With our defaults, $\tau_{\text{alone}} = .8$, $\tau_{\text{help}} = .7$ and $\eta_H = 1.4$, and $a = 1.3$, the interval runs from 1.07 below to 0.43 above the learner’s ability (Figure 3a). The proposition also says something practical: the width of the zone depends on how strong the available help is. Better support does not only make learning easier; it makes more content learnable.

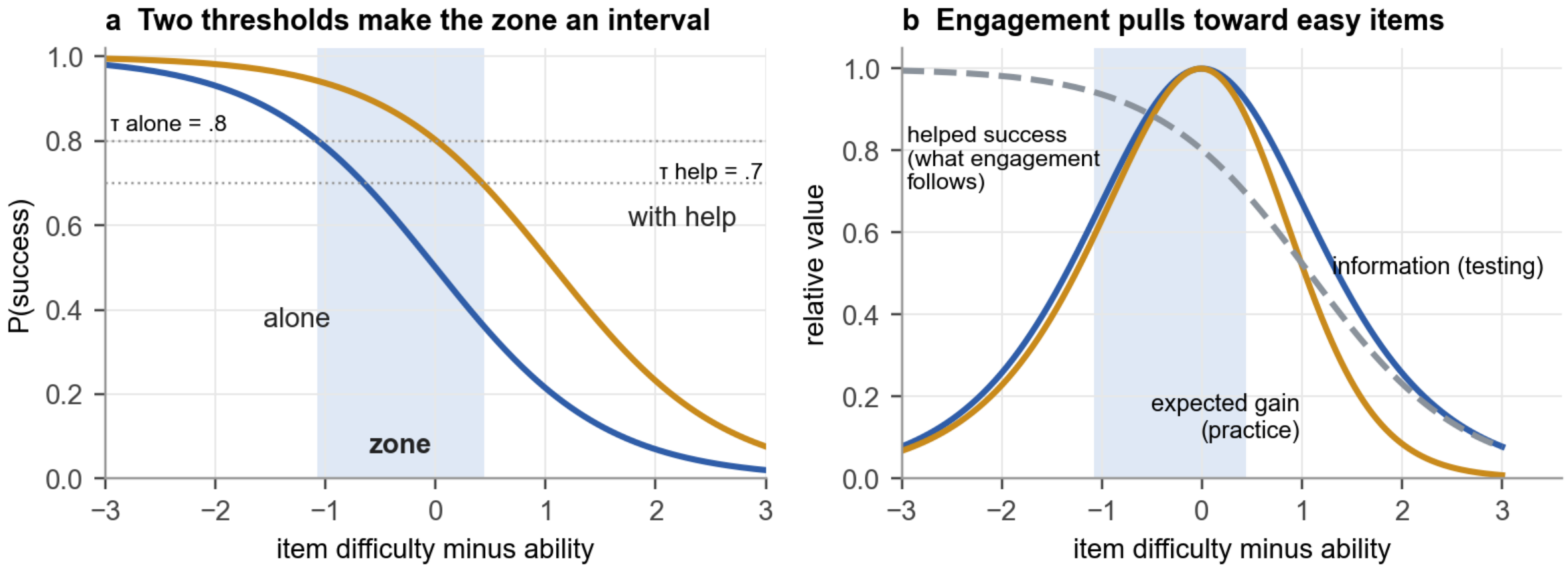

**Figure 3.** *The zone and three objectives.* (a) Success alone and with help as a function of relative difficulty, for $a = 1.3$, $\eta_H = 1.4$. The shaded interval satisfies both thresholds. (b) Each curve is scaled to its own maximum, except helped success, which is a probability. Item information and model-expected gain peak in almost the same place, while helped success keeps rising as items get easier.

### 3.3 The objective

Many activities may be within reach. Among those that are feasible, the policy maximizes

$$U(i) = \underbrace{w_{o(i)}\,\Delta_i + \kappa\, P_H(s,i)\, G(\theta_s)}_{\text{goal progress}} + \lambda\, \mathcal{I}_i(\theta_s)\, \sigma_s^2 - \alpha\, c_{\text{learner}}(i) - \beta\, c_{\text{teacher}}(i),$$

where

- $\Delta_i$ is the model-expected change in *unaided* success on item $i$ after one supported attempt, $\operatorname{logit}^{-1}[\operatorname{logit} P_0 + \gamma P_H] - P_0$;
- $\gamma$ is an assumed learning step, .9 in the kernel;
- $G(\theta) = \sum_j w_{o(j)}\, \partial P_0(\theta, j)/\partial\theta$ is how much general growth serves all goals together, with a small spillover rate $\kappa$;
- $\mathcal{I}_i = a_i^2 P_0(1 - P_0)$ is Fisher information. Its weight $\lambda$ is positive only while $\sigma_s$ exceeds a target, so the system tests more when it knows less;

- $c_{\text{learner}}$ and $c_{\text{teacher}}$ are effort costs.

The $\kappa$ term does not depend on the item’s own goal weight and favors items that are easier with help, so it must stay small; if no item in the zone serves a goal, it alone would decide, and a system should report that case to the teacher. If nothing in the zone is feasible, the policy takes the item nearest to it and says so. The top choice is returned with two alternatives and a machine-readable reason.

The systems in Section 1 are not alien to this formula. They are what remains of it when parts are taken away.

**Proposition 2 (familiar systems as limits).** Consider a finite set of items and the objective $U$ *without* the zone constraint, with ties broken by the remaining terms. (i) As $\lambda \to \infty$ with other terms fixed, the policy is maximum-information adaptive testing. (ii) If learner cost is $-\log P(\text{complete})$ and $\alpha \to \infty$, it is an engagement recommender. (iii) If instead goal weights are equal, $\lambda = \alpha = \beta = 0$, and items are restricted to the smallest attainable distance from a target $P_0$, it is difficulty matching.

*Proof.* On a finite set, the largest gap in the dominant term eventually exceeds any bounded difference in the others, so that term orders the items; in (iii) the restriction does. With the zone constraint in place the same limits hold *within the zone*. ∎

**Proposition 3 (engagement prefers what is already easy).** If the probability of completion is strictly increasing in $P_H$, then among items that differ only in difficulty the engagement recommender chooses the easiest. If learning gain contains the factor $1 - P_0$, its gain tends to zero as the supply of easy items grows.

*Proof.* $P_H$ is strictly decreasing in $b_i$, so completion is maximized at the smallest $b_i$; as $b_i \to -\infty$, $1 - P_0 \to 0$. ∎

Proposition 3 is elementary, but it explains Aguo’s Tuesday. No bad intention is needed. A system that is rewarded for completion, in a population that completes what it finds easy, will drift toward what has already been learned.

Figure 3b shows a less expected point. Expected gain and information peak at nearly the same difficulty. Without goals, a policy that maximizes this expected gain is therefore hard to tell from an adaptive test. The coincidence depends on the assumed gain: with a larger learning step $\gamma$ the peak moves toward harder items, and other laws of learning (Section 9) put it elsewhere. Under our defaults, this is why the two picked the same activity in Figure 1. What separates teaching from testing here is mainly $\mathbf{w}$, the goals.

### 3.4 Content first, form second

Let $q_m$ be the expected success of the chosen item in form $m$. The policy keeps the forms with $q_m \geq \max_{m'} q_{m'} - \epsilon$ and, among those, picks the one this learner tends to complete, estimated from their own counts shrunk toward the rate of peers. Engagement thus orders forms that are equally good for the goal. By construction it cannot change the content.

A language model may word, voice or illustrate the chosen activity and explain the choice to the teacher. It receives the decision as input and has no write access to it.

### 3.5 Teacher judgment as data

The teacher sees the proposal, its alternatives and its reason, and may accept, replace or veto. The update is deliberately modest:

- a **replacement** given for a goal reason is read as a pairwise preference and moves the two goal weights by one bounded multiplicative step, $w \leftarrow w\, e^{\pm\rho}$;
- a **veto** excludes the item;

- an **acceptance** changes nothing, because accepting is also what a busy teacher does by default.

### 3.6 Evidence and mastery

Every attempt is written to an append-only ledger with the item, form, level of help, day and context. The learner state is a function of the ledger, so any belief can be recomputed and explained, and withdrawing a record has exactly the effect of never having recorded it.

This is the second thing that finishing leaves out. Success with help and success alone enter through different $\eta_h$. For mastery the rule is stricter. An item is mastered only by a **withdrawal check**: a success with no help, on a later day, in a different context from first exposure. Checks are scheduled at growing intervals (3, 7, 14 and 30 days), following evidence for retrieval practice and spacing (Cepeda et al., 2006; Roediger & Karpicke, 2006). A failed check removes the mastered status.

**Algorithm 1. One pass of the loop**

```
input: item model, ledger, teacher model T
require at least one goal in T with positive weight        # otherwise: stay pending
1  S  <- replay(ledger)                                    # IRT posterior, residual, memory, mastery
2  if a withdrawal check is due: propose it, with no help
3  else F <- items that satisfy the constraints in T, not mastered, not seen today
        Z <- items in F with P0 <= tau_alone and PH >= tau_help
        i <- argmax U over Z       (if Z is empty: nearest item to Z, flagged)
        m <- most completable form among those adequate for i
4  the teacher may accept, replace or veto; update T
5  the learner tries alone; help is offered only if needed
6  append the outcome to the ledger; go to 1
```

## 4. Implementation

The loop is implemented as a small JavaScript kernel with no runtime dependencies in the algorithmic part. Five modules mirror Section 3: `measure` (IRT posterior, information, zone), `collab` (fold-in of collaborative factors, form engagement), `teacher`, `policy` and `loop`. All functions are pure and deterministic; given a ledger and a teacher model the recommendation can be reproduced exactly.

The kernel runs on DeepSeek Harness, an agent runtime built on Cordis, whose plugins declare what they depend on and activate only when those dependencies are present (Shi et al., 2026). We use this to enforce one principle, no destination and no recommendation. The policy plugin depends on the item, learner and teacher models. With no teacher model, or one with no positive goal, the policy stays *pending* and the system cannot recommend. When the teacher model is removed the policy is withdrawn.

Fourteen automated tests cover the properties stated above, among them both endpoints of Proposition 1, the empty-zone condition, the inability of engagement to change content, the equivalence of revoking and never recording, and the refusal to recommend without a goal.

A live demonstration lets readers set goals for five fictional learners, from a second grader to a retired adult, and watch the kernel’s decision change (https://www.mplai.org). The aggregate results of the four studies can be downloaded from the same site. Only the first of these fields, Chinese reading, has data behind it in this article. The others illustrate how to connect a new field.

## 5. Overview of the Studies

The full claim of MPL is causal: students in the loop become more capable on their own than they otherwise would. That needs a field trial, which we have not run. What can be tested now is whether each link of the loop carries the load the design puts on it. The four studies follow the questions a skeptical teacher might ask (Table 2).

**Table 2**

*Four questions, and what would count against the design*

| Study | Question | Data | Evidence against the design |
|---|---|---|---|
| 1 | Isn’t a finished problem a finished problem? | tutoring logs with dates (ASSISTments 2012) | how a problem was finished makes no difference later; a check on a later day says no more than one on the same day |
| 2 | Can a system know my student quickly, and is there anything suitable to give? | tutoring logs (2009, 2012); Chinese character bank and graded texts, grades 1–6 | similar learners add nothing to measurement; long tests; too few matching texts |
| 3 | Doesn’t each child have a best way to learn? | 401 children, three presentation forms | stable personal best forms, which our design would then have to serve |
| 4 | What does each part add, and does it beat a good curriculum? | simulation on a real item bank, five assumed laws of learning | gains only under the law that favors us; parts that add nothing; a curriculum that does better |

Studies 1–3 analyze existing data. None was preregistered, and all analyses are exploratory. ASSISTments data come from a platform used in US schools for mathematics homework and practice (Feng et al., 2009; Heffernan & Heffernan, 2014). The reading data were collected in earlier assessment projects of the authors’ laboratories; we use de-identified records and report aggregates only.

## 6. Study 1: What Does a Finished Problem Tell Us?

On Wednesday Aguo finished her homework with a chatbot, and it counted as complete. Would it matter if someone had written down *how* it was completed, or had asked again on another day?

### 6.1 How it was finished

The first question has been asked on this platform before (Y. Wang & Heffernan, 2011), with 200 students in a mastery-learning class. We repeat it with 13,798 learners, look only at problems solved at least a day later, and compare each learner with himself or herself.

**Method.** The 2012 data carry dates. We took pairs of consecutive, different problems by the same learner in the same skill and classified how the first was completed: alone at the first attempt; after hints that stopped short of the answer; by retrying without hints; or after the answer was shown. The outcome was correctness on the second problem at first attempt without help. We estimated differences with learner and skill fixed effects and learner-level bootstrap intervals, separately by delay. Because knowledge tracing already uses first-attempt correctness, we then asked what the kind of help adds: we predicted the later outcome for held-out learners from their history, problem and skill difficulty, and first-attempt correctness, with and without the kind of help.

**Results.** At a delay of at least one day (330,717 pairs), unaided success followed 74% of problems solved alone, 63% of those solved by retrying, 57% of those solved after hints and 47% of those where the answer was shown (Figure 4a). Most of this spread reflects who needed help, and with what. Adjusted for learner and skill, the differences from *alone* were −.021 [−.029, −.014] for retrying, −.052 [−.068, −.037] for hints and −.087 [−.093, −.080] for a shown answer. After a week or more they were −.029, −.071 and −.089.

Among problems *not* solved at the first attempt, the kind of help still mattered: compared with retrying, later success was lower by .034 [.014, .053] after hints and by .056 [.045, .066] after a shown answer, with learner, skill and the difficulty of both problems held constant. As a predictor its contribution was small. For held-out learners it raised AUC after a failure from .708 to .711 and lowered log loss by .0017 [.0004, .0030]; over all problems the change was negligible (.7406 to .7408).

## 6.2 When it was checked

**Method.** The second half of our argument is that a check should come on a later day. We took every response with at least one earlier attempt in the skill and noted whether the last attempt had been on the same day or an earlier one. Each response is thus a check, passed if it was correct at the first attempt without help. The outcome was unaided success on the learner’s next different problem in the skill, at least one, three or seven days afterwards. We adjusted for learner, skill, the difficulty of both problems, the number and success rate of earlier attempts, and the delay to the outcome.

**Results.** Of 337,820 checks, 107,555 came on a later day. A learner who passed a later-day check was more likely to succeed next time than one who passed a same-day check (+.015 [.011, .019]), and one who failed a later-day check was less likely than one who failed a same-day check. The distance between passing and failing was .081 for later-day checks and .044 for same-day checks (Figure 4b). The pattern was the same when the next problem came at least three days later (.075 against .041) or seven (.076 against .040). In a direct comparison on 83,656 checks from held-out learners, adding the timing of the check lowered log loss by .0010 [.0007, .0013] and raised AUC from .7518 to .7530; adding the kind of help did neither reliably (.00007 [−.00004, .00018]).

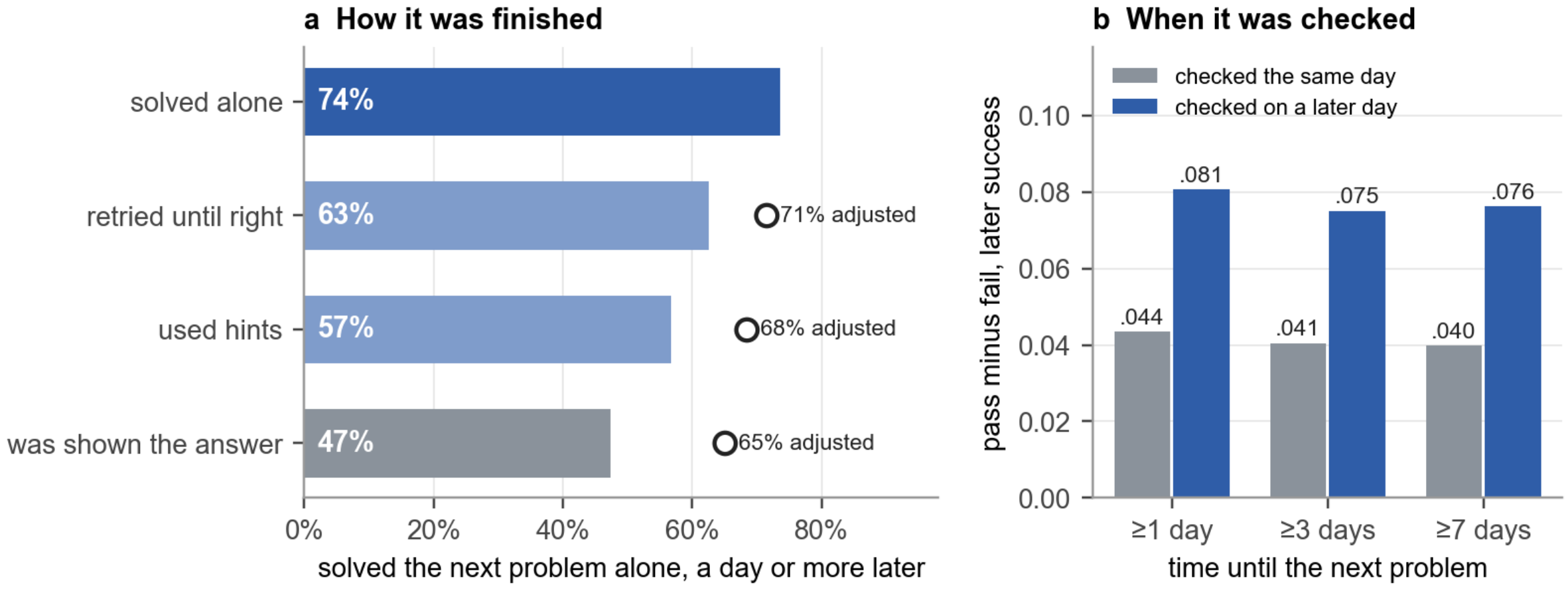

**Figure 4.** *How it was finished, and when it was checked.* (a) Unaided success on the learner’s next problem in the same skill, at least one day later, by how the previous problem had been completed. Dark bars are unadjusted. Open circles keep the *alone* rate fixed and subtract the difference adjusted for learner and skill. (b) Adjusted difference in later unaided success between passing and failing a check, by whether the check came on the same day as the previous practice or a later one, for three minimum delays to the outcome.

**Interpretation.** A completion count treats four different histories alike. The log itself does not, since it records hints and attempts; it is the objective that ignores them. For a system that already tracks first-attempt correctness, knowing the kind of help adds a little. Knowing *when* the check happened adds more: the same correct answer, or the same failure, says almost twice as much about next time if it comes on a later day. Neither turns a weak predictor into a strong one. Their value lies in what a system chooses to count.

The analysis is observational. Learners ask for help when they find a problem hard, so the numbers do not show that hints harm learning. Learners who meet a skill again on another day are not a random sample; teachers and the platform’s own retesting decide who does. Fixed effects reduce such problems without removing them, and may introduce bias of their own when past performance affects later outcomes. Nor does a passed check prove mastery: unaided success followed a passed later-day check 78% of the time.

# 7. Study 2: Knowing a New Student, and Having Something to Offer

A feed knows a new viewer within minutes. A teacher may need weeks to know a new student. Study 2 asks how quickly a system can learn where a student stands, whether knowing *similar* students helps, and whether suitable material exists once the student is known.

## 7.1 Do similar learners help?

We expected them to. Joining measurement with collaborative filtering was the idea from which this project began.

**Method.** We used two public data sets: 2009–10 (145,147 responses, 1,240 learners, 4,341 problems after filtering) and 2012–13 (2,317,988 responses, 15,059 learners, 27,683 problems). Learners were split at random into training (70%), validation (10%) and test (20%) groups, with five random splits for 2009 and three for 2012. Test learners were never seen in training. For each we folded in the first $n$ answers and predicted the next 20. We compared the item’s mean success rate, a two-parameter IRT model, a collaborative model with an item bias and latent factors but no ability scale, and the hybrid of Section 3.1. Factor dimension, regularization and factor level (problem or skill) were tuned on validation learners.

We also compared ways of choosing questions. With 30% of each test learner’s answers held out for scoring, the remaining answers were revealed one at a time, chosen at random or by maximum information.

**Results.** On the large data set, all learner models improved quickly with evidence (Figure 5a). After 20 answers, AUC was .709 for item means, .738 for the collaborative model, .746 for IRT and .744 for the hybrid. The hybrid was slightly below IRT in every split at every length from 5 to 40 answers (differences −.001 to −.003), and the collaborative model alone was below IRT in every split (−.002 to −.011). On the small data set the hybrid was at most .003 better on average, with the sign varying across splits. With no answers at all, the item mean was the best predictor (.709 against .704).

Choosing questions by information helped. After five questions on the large data set, AUC was .727 with informative questions and .719 with random ones; reaching the same accuracy at random took about ten.

**Interpretation.** Our starting idea did not hold up. For estimating competence, we found no benefit from adding these collaborative factors to a measurement model. We did not test sequence models such as deep knowledge tracing, which use similarity between learners differently. This agrees with earlier reports that well-specified IRT matches more flexible models on this task (K. H. Wilson et al., 2016). We keep the residual term in the formalism because other domains may have more shared structure than mathematics practice, but it should be switched on only after passing this comparison on local data. Collaborative information keeps a second and more modest role, in form and engagement.

## 7.2 How many questions, and which text?

Chinese reading is a demanding test for a framework of this kind. Characters are learned over years, and the curriculum standard expects about 1,600, 2,500 and 3,000 by the end of grades 2, 4 and 6 (Ministry of Education of the People’s Republic of China, 2022). The properties of characters taught at school change systematically with grade (Shu et al., 2003). The laboratories of two authors have built instruments that supply both sides of the match.

**Method.** The character bank has 522 items with two-parameter calibrations, each linked to the textbook volume in which the character is taught. We used ability estimates from 7,403 children in grades 1–6. For 300 simulated children per grade, with abilities drawn from the real distribution, we generated answers from the calibrated model and counted how many items were needed to reach a standard error of .30 when items were chosen adaptively or at random. The prior was the grade’s own mean and spread.

For texts we used 240 passages placed on a reading scale together with percentile norms by grade from 44,609 records. On this scale a reader whose score equals a text’s level is expected to answer 75% of its questions, and the laboratory’s matching rule treats expected success of 70–80% as a good fit. We counted the passages in that band for readers at the 10th, 50th and 90th percentiles.

**Results.** Adaptive selection reached the target precision with a median of 5 items in grades 1–4, 7 in grade 5 and 9 in grade 6. Random selection needed 16 to 50.5 (Figure 5b). At that point the correlation with true ability within a grade was .93 in grade 1 and .84 to .89 in grades 2–6; after 20 adaptive items it was .90 to .98. So few items suffice because these characters discriminate sharply (median $a$ = 1.89) and because we start from the grade’s own distribution (standard deviations of .53 to .78). A bank with weaker items, or a learner of unknown grade, would need more. The answers were generated from the model itself, so these figures are upper bounds on real performance, and they concern character recognition, not reading as a whole.

Texts were a different matter (Figure 5c). A median reader in grade 2 had 69 fitting passages of 240; in grade 5 the number was 8, and in grade 6 it was 2. A reader at the 90th percentile had 4 in grade 3 and none from grade 4 on. For these readers nearly every passage is too easy. (The band here is the laboratory’s matching rule for independent reading. It is narrower than the zone of Section 3.2, which would admit harder passages if help were at hand.)

**Interpretation.** Measuring one well-defined skill is cheap once a sharp, calibrated bank exists; it takes a few minutes, not weeks. Supply is the bottleneck, and it is worst for strong readers. A better algorithm cannot recommend a text that does not exist. This is where generative AI may matter most for MPL, as a source of new candidate items that must be calibrated before use.

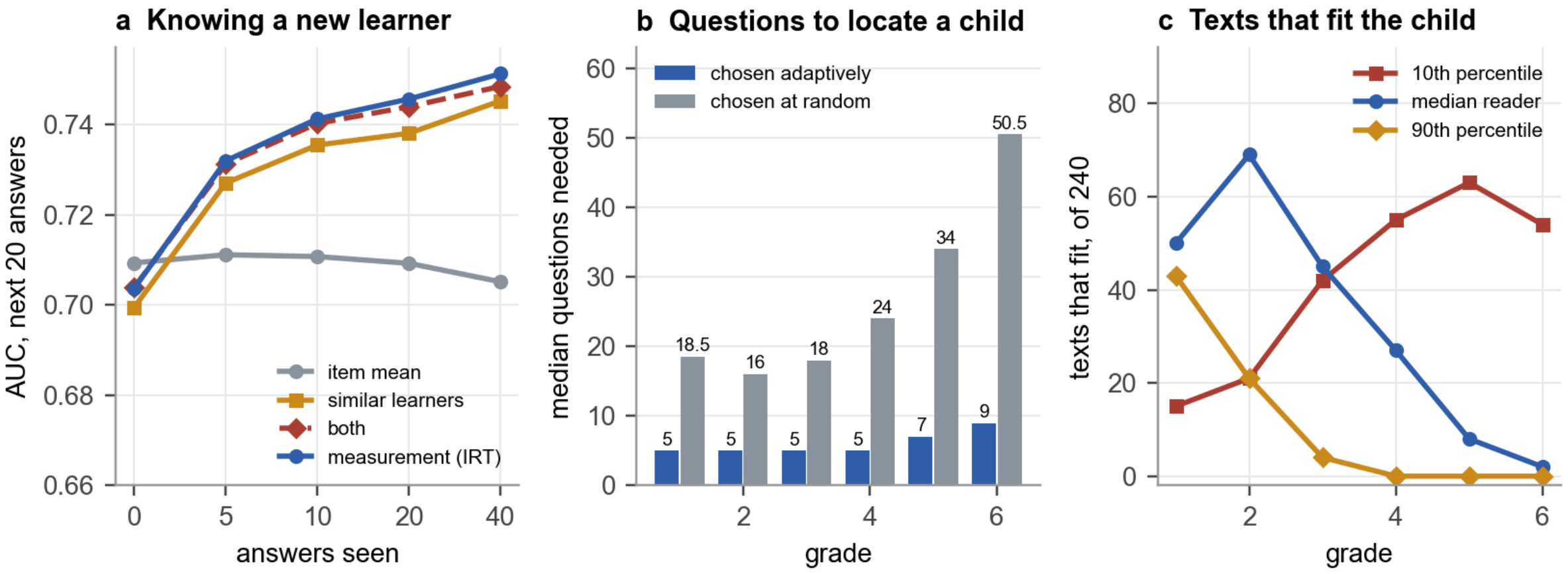

**Figure 5.** *Knowing the student, and finding a text.* (a) Accuracy (AUC) in predicting a new learner’s next 20 answers, 2012 tutoring logs, mean of three learner splits; the vertical axis is truncated. (b) Median questions needed to reach a standard error of .30, simulated answers on the calibrated character bank. (c) Passages with expected success of 70–80% for readers at three percentiles.

## 8. Study 3: Can We Find a Personal Best Form?

If Aguo seems to understand better when she listens, should the system always read to her? Many products promise to find each child’s best way to learn. We had data to test the promise.

**Method.** In an earlier study, 401 children in grades 1–4 answered ten comprehension questions on each of six passages: two they listened to, two they read, and two they read while listening. Passages were rotated across forms, so that each of the nine passages appeared in all three. We estimated form effects with child and passage fixed effects and child-level bootstrap intervals. We then asked whether a child’s preference for a form is a stable trait, by correlating form differences between the first and the second passage of each pair, and whether it is useful, by assigning each child the form that looked best on one passage and scoring it on the other.

**Results.** Reading while listening gave higher comprehension than reading alone (+.069 [.054, .085]) or listening alone (+.064 [.050, .079]); listening and reading did not differ (+.005 [−.012, .022]). The benefit was larger for the quarter of children with the lowest reading scores on the *other* passage: .143 [.102, .184] against .066 [.042, .091]. It was also larger in lower grades (.100 in grade 1, .039 in grade 4), so level and grade cannot be separated here.

Differences between children were another story (Figure 6). Overall comprehension was consistent across halves ($r = .71$), but form preferences were not: $r = .19$ for listening against reading, .13 for both against reading, and .04 for both against listening. Giving every child their own apparent best form led to *lower* scores than giving everyone both forms (−.028 [−.043, −.012]).

This does not mean that children have no preferences. Each difference rests on two ten-question passages, one per form, and such differences are noisy by construction. The covariance between the two halves gives an estimate of the stable part: a standard deviation across children of .097 [.068, .120] for listening against reading, .074 [.038, .097] for both against reading, and .043 [.000, .077] for both against listening. The first two are as large as the average benefit of reading while listening. To identify a child’s own preference with a reliability of .70 would take about 10 passages in each form for listening against reading, and about 16 for both against reading.

**Interpretation.** Form matters for this task and depends on what the learner can do, most plausibly because audio carries part of the decoding. A personal preference may exist, but one or two passages cannot reveal it, and acting on them does harm. This is comprehension under a condition, not learning. If the goal is to learn to decode, audio could remove the very practice that is needed, which is why the goal has to be fixed first. The average benefit is also larger than the literature suggests for self-paced reading (Clinton-Lisell, 2023) and may not generalize.

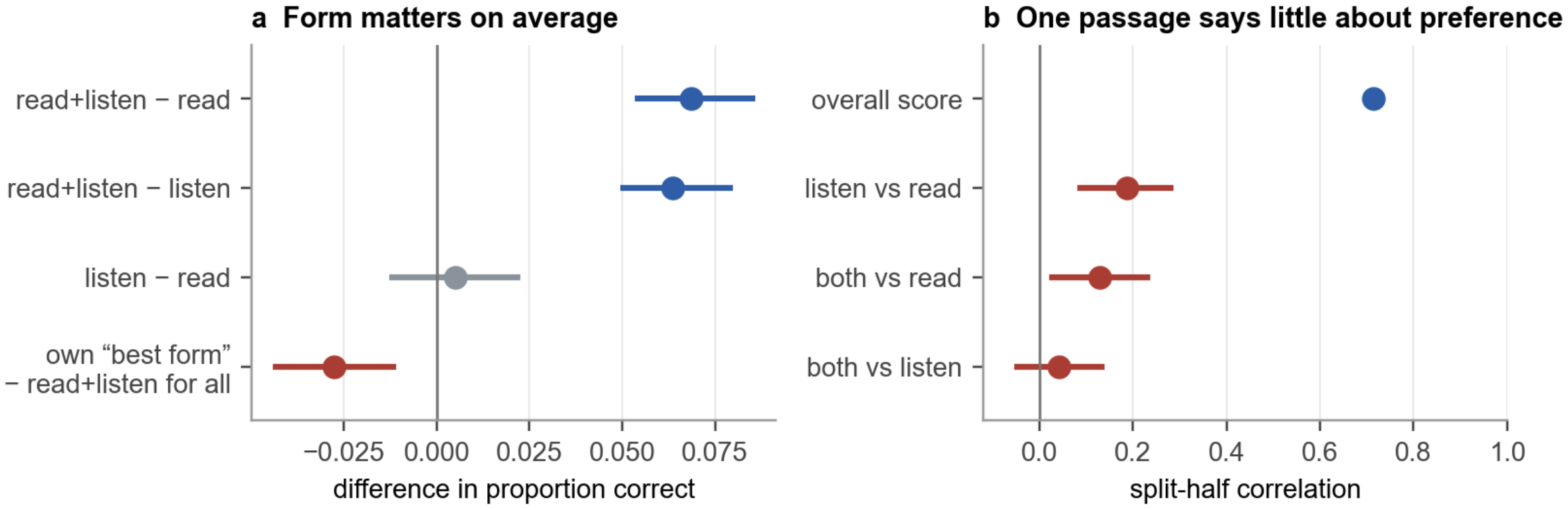

**Figure 6.** *Form of presentation, 401 children.* (a) Differences in proportion correct with 95% bootstrap intervals. (b) Correlation between two passages for overall score and for form differences.

## 9. Study 4: The Whole Loop, Under Five Assumptions About Learning

The last question is what happens when the parts work together, week after week, and how much depends on beliefs about learning that no one can yet verify.

### 9.1 Method

**Why simulate, and what it can show.** A simulation cannot show that MPL works, because it contains our assumptions about learning. It can show which conclusions depend on those assumptions. We therefore fixed everything we could with real data and varied the part that nobody knows: how much a learner gains from an attempt at a given difficulty.

**Learners and items.** We simulated ten worlds of 96 learners each. A world has its own shared structure among items and its own learners, in grades 2–5 with abilities drawn from the real distribution for their grade, and the 522 calibrated characters. The learner’s true state also includes a collaborative component, a personal response to help and personal form preferences, none of which the policies observe directly. The policies receive a noisy version of the true item factors, which favors collaborative filtering compared with having to estimate them.

**Schedule.** After 15 placement items, identical for all policies, a learner has 40 sessions over eight weeks with six activities each. The learner may skip an activity; the probability of completing it rises with expected success and with the preferred form. Practice fades by 1.2% a day.

**Goals and outcome.** The teacher’s goals give weight 1 to characters of the current year, .5 to earlier years and 0 to later years. The main outcome is the goal-weighted gain in the *true* probability of unaided success one week after the last session. We also report gains on current-year characters and on the whole bank.

**Five learning laws.** The gain from one attempt is *support*: proportional to $P_H(1 - P_0)$; *success*: proportional to $P_0$; *flat*: constant; *struggle*: proportional to $1 - P_0$; or *threshold*: ten times larger inside the zone than outside. Only the last is the literal claim of the zone.

**Policies.** Five policies from the first version of this study: *engagement* (highest expected success, favorite form), *testing* (maximum information), *matching* (success closest to .75), *curriculum* (current-year characters in textbook order, repeated) and *MPL*. Five ablations each remove one part: teacher goals, collaborative residual, form by engagement, withdrawal checks, or the zone as a hard filter.

**A fairer comparison.** In that version MPL knew the goals by which it would be judged, and its competitors did not. A policy that is told the scoring weights should beat policies that are not, whatever its other merits. We therefore added five policies that receive the same goals and the same rule for choosing form as MPL: *goals at random* (items drawn in proportion to goal weight); *goals with review* (two current-year characters in textbook order, then one from earlier years); *goals, matched* (weight times closeness to a success rate of .75); *goals, tested* (weight times information); and *weakest goal first* (weight times the probability of failing alone, $w_i(1 - P_0)$). The last three use MPL’s learner estimate but not its gain formula, zone or checks. We also gave the *curriculum* policy MPL’s rule for choosing form.

All policies face the same learners. The world is the unit of replication: intervals are $t$ intervals over the ten world means. They describe simulation noise, not uncertainty about real students. Appendix A lists all parameters.

**Development history.** A first full run exposed two faults in the kernel: credit for practice never faded, and mastered items were never checked again. We corrected both and repeated every condition; the tables give the second run. The correction raised MPL’s goal-weighted gain by .003 to .005. Before it, MPL was ahead of the fixed curriculum by .001 or less under the flat and struggle laws. Earlier, in pilot runs, we had also lowered the rate at which any practice raises general ability by a factor of ten. The first value made learners grow far faster than the yearly growth seen in the real ability data and hid the differences between policies; the kernel’s spill-over rate was lowered to match. The *threshold* law was added after the pilots. Both full runs are archived. The goal-aware policies and the ten worlds were added after an internal review of this manuscript, and we report them whatever they showed.

## 9.2 Results

Table 3 gives the gains for every policy under every law.

**Table 3**

*Gains in true unaided success one week after practice (mean of ten simulated worlds, 96 learners each)*

| Policy | Support | Success | Flat | Struggle | Threshold | Current year (support) | Whole bank (support) | Completed |
| --- | --- | --- | --- | --- | --- | --- | --- | --- |
| *Do not know the goal weights* | | | | | | | | |
| Engagement | .003 | .040 | .024 | .002 | .004 | .003 | .002 | 83% |
| Testing | .035 | .044 | .039 | .026 | .029 | .049 | .047 | 73% |
| Matching | .034 | .056 | .044 | .023 | .033 | .042 | .036 | 75% |
| Curriculum | .057 | .073 | .067 | .043 | .043 | .106 | .028 | 74% |
| *Know the goal weights, or teach the same curriculum* | | | | | | | | |
| Curriculum, with form rule | .060 | .079 | .073 | .047 | .043 | .112 | .029 | 80% |
| Goals with review | .054 | .073 | .066 | .041 | .042 | .088 | .030 | 81% |
| Goals at random | .046 | .068 | .059 | .035 | .035 | .065 | .026 | 81% |
| Goals, matched | .043 | .081 | .067 | .032 | .032 | .081 | .022 | 82% |
| Goals, tested | .065 | .091 | .081 | .049 | .048 | .104 | .035 | 81% |
| **Weakest goal first** | .083 | .088 | .092 | .068 | .052 | .126 | .046 | 79% |
| **MPL** | .064 | .082 | .072 | .047 | .057 | .090 | .043 | 78% |
| *MPL with one part removed* | | | | | | | | |
| − teacher goals | .044 | .049 | .044 | .032 | .042 | .057 | .054 | 77% |
| − collaborative residual | .062 | .076 | .069 | .046 | .052 | .087 | .044 | 78% |
| − form by engagement | .062 | .078 | .069 | .045 | .056 | .089 | .042 | 74% |
| − withdrawal checks | .063 | .077 | .069 | .047 | .058 | .083 | .050 | 80% |
| − hard zone filter | .070 | .090 | .081 | .052 | .057 | .108 | .040 | 78% |

*Note.* The first five columns give the goal-weighted gain under each learning law. The two curriculum policies teach current-year characters only. For the difference between MPL and any other policy, 95% intervals reach at most about .003 on either side of the mean.

**Knowing the goals matters, by construction and by a lot.** Policies that knew the goals gained more on them. Removing the goals cost MPL 26–40% of its goal-weighted gain. Part of this is a truism, since the outcome uses the same weights. The price is also visible: without goals, gains over the whole bank were as large or larger under every law. Goals do not make learning more efficient in general. They decide where it happens.

**Knowing the goals is not enough.** Drawing goal items at random did worse than the plain curriculum under every law. Nor was adding any learner estimate enough: *goals, matched*, which aims at a success rate of .75, also trailed the curriculum under four laws. What worked was aiming the estimate at what the learner cannot yet do.

**Our formula was not the best way to combine them.** *Weakest goal first* beat MPL under four of the five laws, by .006 to .021, and in at least nine of ten worlds each time (Figure 7a). On current-year characters it also beat the curriculum under all five. MPL led only under the *threshold* law (by .004), the one that as-sumes the zone. *Goals, tested* also matched or beat MPL under the same four laws. The extra machinery in MPL, namely the zone and the gain formula, cost more than it returned in this simulation.

We did not expect this, and it is the most useful result of the study. A developer can start with one line: among the things the teacher wants, offer what the student is least likely to manage alone, and help if needed. It has limits that the simulation does not show. Always offering the hardest useful item may discourage a child, and our model of completion includes only a mild cost for difficulty. The rule was also added after we had seen the other results, and has not been tested outside this simulator.

**The hard zone filter is part of the reason.** Removing it raised MPL’s gain under four laws, by .005 to .009, and made no difference under the threshold law, where the zone is true by assumption. Without the filter MPL also did as well as the curriculum on current-year characters, or better, under all five laws. The filter excludes hard but important items that the goal term would have chosen. In the original runs, relaxing the help threshold from .7 to .5 recovered part of the loss (.065 to .070 under the support law) and tightening it to .8 made it worse (.055).

**The fixed curriculum remains a serious baseline.** MPL led it on the goal-weighted outcome under all five laws, by .004 to .014. But part of that lead came from choosing the form a learner tends to complete: given the same form rule, the curriculum was level with MPL or slightly ahead under two laws. On current-year characters the curriculum beat full MPL under four laws. In the original runs it also overtook MPL with time, .076 against .073 after 80 sessions, having trailed .038 to .048 after 20.

**The quality of goals matters as much as their presence.** In the original runs, when a quarter of the current-year goals were replaced with characters from later years, MPL’s gain under the support law fell from .065 to .057, the level of the fixed curriculum. With half replaced it was .049, and with all replaced .033, below MPL with no goals.

**Engagement completes most and teaches least, as assumed.** The engagement policy had the highest completion of the original policies (83% against 78% for MPL) and the lowest goal-weighted gain. This illustrates Proposition 3 and does not test it: we assumed that learners finish what they find easy, and three of the laws give easy items almost nothing. Real feeds pursue more than ease. Even under the *success* law, which rewards easy practice, the policy reached .040 against MPL’s .082.

**Smaller parts.** Letting engagement choose among forms raised completion by about 5 points and gains by .001 to .004. The collaborative residual added .001 to .006, in a simulator that we had given such structure although Study 2 found none. Withdrawal checks changed gains by −.001 to .004. Nor did the simulation validate them as a certificate: in the original run under the support law, items confirmed by a check had a true unaided success of .82, the same as items whose last record was a success with help. The simulator has no mechanism by which a later-day answer could tell more than an earlier one, apart from fading. The evidence for later-day checks comes from Study 1.

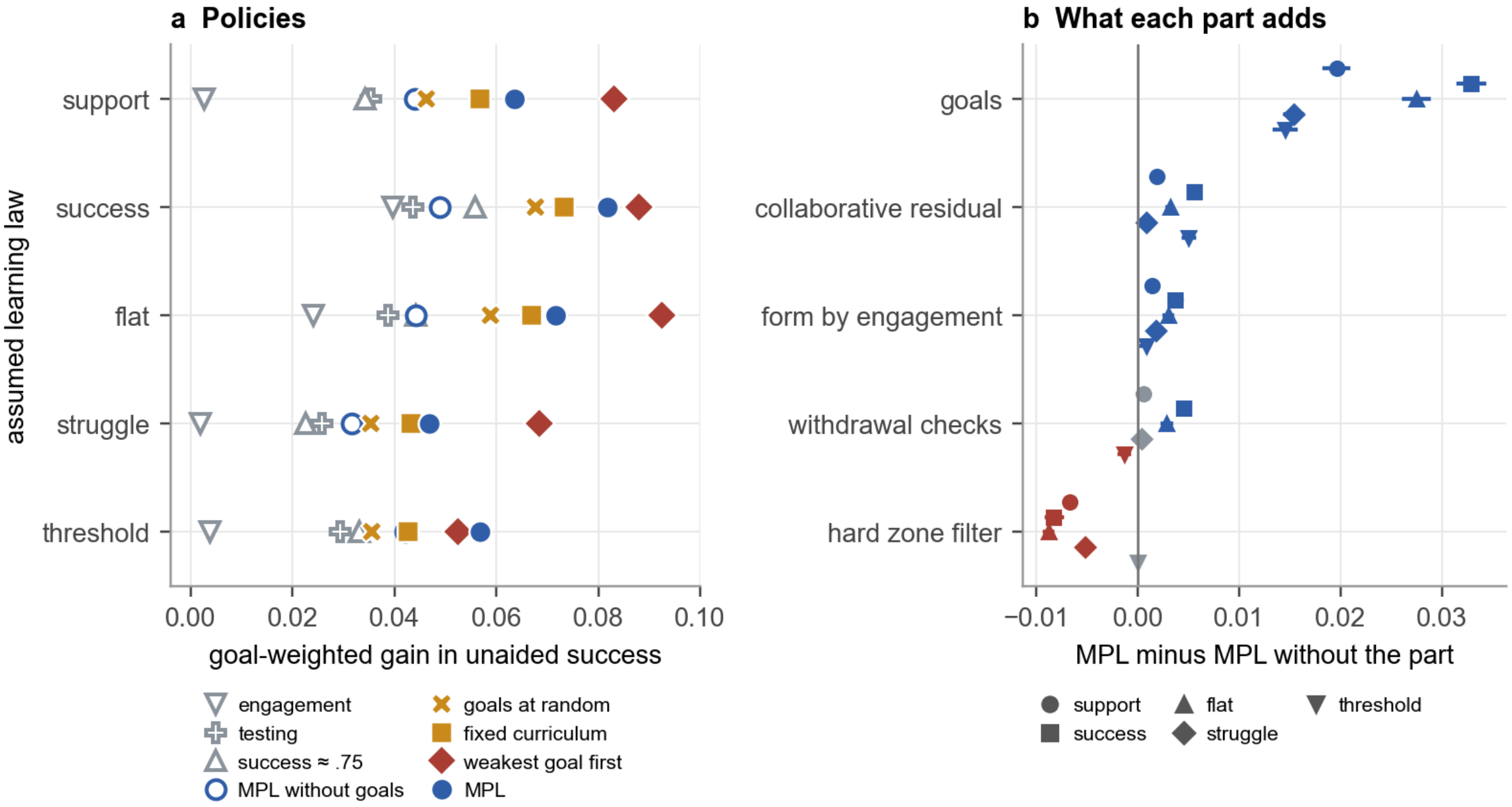

**Figure 7.** *Closed-loop simulation, ten worlds.* (a) Goal-weighted gain by policy and assumed learning law. Filled symbols: policies that know the goals, and the fixed curriculum. Open symbols: policies that do not know them. (b) MPL minus the same policy without one part, with 95% intervals over worlds. Blue: the part helps; brick: it costs; gray: the interval includes zero.

# 10. Discussion

## 10.1 What we learned, including where we were wrong

We began with Aguo’s three evenings and a suspicion that systems which count finishing will miss learning. The logs support the suspicion in a modest form: how a problem was finished says something about next time, and an answer given on a later day says almost twice as much as one given the same day. The studies were less kind to some of our own ideas (Table 4).

**Table 4**

*Design claims after four studies*

| Claim | Status | Consequence for the design |
| --- | --- | --- |
| Completion hides how and when a success happened | Supported, observational; largest for the timing of the check | Record help; trust later-day evidence more |
| Goals should be inside the selection rule | Supported in simulation, partly by construction; depends on goal quality | Goals are required; time should go into getting them right |
| Our gain formula is a good way to choose the next step | Not supported: *weakest goal first* did better under four of five laws | Start with the simple rule; added parts must beat it |
| The zone should be a hard constraint | Not useful in our policy, except where learning really has thresholds | A safeguard against discouragement at most; to be tested |
| Engagement is the wrong objective for content | Illustrated in simulation, consistent with field reports | Engagement is limited to form |
| Adaptive measurement is short enough for daily use | Supported for character recognition, on model-generated answers | Short placement, then measurement while practicing |
| These collaborative factors improve competence estimates | Not supported | Optional; must earn their place on local data |
| A child’s best form can be found from a passage or two | Not supported; a stable preference may exist | Form follows the task and the level |

| Claim | Status | Consequence for the design |
| --- | --- | --- |
| Withdrawal checks increase learning | Not shown | Kept as evidence, not as a treatment |
| MPL beats a good curriculum | Mixed: broader goals yes, current-year list no | The curriculum is a comparison to beat |

Three points deserve comment.

First, **a goal and a learner estimate, simply combined, did better than our formula.** Random goal items were poor, and learner estimates without goals went to the wrong places. Multiplied together, weight times what the learner cannot yet do, they beat the longer formula under four of five laws. In the terms of human–AI interaction, the most valuable input came *before* the machine acted and was not a review of what it had done. In our simulation that input was a grade-level list, which a syllabus could supply. What a teacher adds beyond the syllabus, and whether teachers can state goals well, is the question the simulation leaves open. Putting goals in the objective also gives a precise meaning to constructive alignment (Biggs, 1996) in an adaptive system.

Second, **measurement and recommendation combine, but not in the way we expected.** We hoped that collaborative filtering would sharpen the estimate of the learner. It did not. The useful combination is a division of labor: measurement says where the learner is and what is within reach, the teacher’s goals say which of the reachable things matter, and collaborative signals help with how to present them.

Third, **the zone is better read as a description than as a filter.** Two thresholds borrow Vygotsky’s distinction between performance alone and with help. Using them to forbid items removed some that were worth attempting. This says something about our filter and nothing about Vygotsky, since a simulation contains whatever law of learning we put into it. A soft version, in which distance from the zone lowers an item’s value instead of excluding it, is an obvious next step. We have not tested it, and we prefer to say so than to report a version adjusted until it won.

## 10.2 What this means for people who build AI

Three changes can be made to a recommender or a tutoring agent without adopting the rest of MPL.

1. **Log the help.** Record whether a success was unaided, followed a hint, or followed the answer. In a chatbot this means recording what the assistant gave away.
2. **Evaluate later and without the system.** Report *delayed unaided success*: the share of learners who succeed on a new item of the same skill, without help, at least a day after the system last helped them with it. Report it next to completion and practice accuracy. If a change to the product raises completion or practice accuracy but not delayed unaided success, it has improved the performance and not the learning.
3. **Take the goal as an input.** Let someone responsible for the learner set it, refuse to recommend without it, and compare any clever policy with *weakest goal first*.

The second is the most important. Benchmarks for AI tutors mostly judge the quality of a reply. Delayed unaided success judges what is left when the reply is gone. Study 1 shows that it can be computed from ordinary dated logs, and also that such logs do not settle causes; for that, learners must be randomized.

## 10.3 How to use MPL

MPL is meant to be used, by a school with a set of graded materials or by a developer whose AI agent already talks with learners in some field. Three roles stay separate: the teacher decides where to go, MPL decides what comes next, and the agent decides how to say it. Table 5 lists the steps.

**Table 5**

*Starting with MPL in a new field*

| Step | Who | What it takes | In Aguo’s case |
| --- | --- | --- | --- |
| 1. Describe the activities | content team | one objective and one difficulty for each activity. Expert ratings can serve as provisional starting values in a pilot; they should be marked as such and replaced by calibration as answers arrive | sixteen activities under four objectives |
| 2. Set the goals | teacher | weights for the objectives that matter now, plus limits on time and content | inference 1, details .5 |
| 3. Locate the learner | MPL | a short adaptive placement, if a calibrated bank exists | a short placement |
| 4. Offer the next step | MPL, then agent | the kernel returns the activity, two alternatives, and a reason. The agent puts it into words but cannot change it | “Predict what happens next” |
| 5. Record the help | agent | alone, after a hint, or shown the answer | one hint |
| 6. Check without help | MPL | a later day, a different context | a new story, three days later |
| 7. Compare | school | the current curriculum as the comparison, judged by unaided performance | see Section 10.5 |

Some of these steps need no AI at all. A teacher with a notebook can write down whether a child finished alone or with help, and can ask again three days later. Study 1 suggests that this record alone is worth keeping.

For each learner the teacher sees the proposed activity, its alternatives, and the reason: which goal it serves, how likely the learner is to succeed alone and with help, and whether the system is teaching or measuring. For a class this can be summarized as who is ready for what, who is stuck, and which goals no one can reach yet. This is a proposal about work as much as about software. If reviewing recommendations costs more than it saves, teachers will accept everything, and the teacher model will become a formality. That is why acceptance is never treated as agreement, and why teacher time belongs in the outcome of any trial.

MPL is not always the right tool. A teacher who only wants this year’s list learned, and has time to repeat it, was served better in our simulation by a fixed curriculum. MPL is for the harder case, in which goals go beyond one list and students start far apart. We think classrooms like those in Liangshan are such a case, but that is a hypothesis and not a finding.

## 10.4 Limits

- **No learning outcomes.** No study here randomized students to MPL or measured learning caused by it.
- **The simulation shares structure with the policies.** Generator and policies use the same response model, and its laws of learning are assumptions. Real learners will violate both, and most likely lower the results of every estimate-based policy, *weakest goal first* included, more than the curriculum’s, since the curriculum assumes less.
- **One ability.** The kernel holds a single ability per field. Aguo, who reads words well but does not yet infer, needs at least two. Until ability is modeled by objective, the estimates suit narrow fields such as character recognition.
- **No language model was evaluated.** The kernel can pass its decision to one, but no study here tests what the model then says.
- **The teacher model is the least tested part.** We simulated goals. We have not observed teachers stating or revising them, and the update rule for judgments is untested. Asking a teacher of eighty to ap-prove every step would also defeat the purpose; in practice goals would be set for a class or group and only exceptions reviewed.

- **The example is an illustration.** Aguo, her activities, and their difficulties are fictional. Figure 1 shows how the rules differ, not how often.
- **Domains.** The evidence comes from mathematics practice and early Chinese reading, where items can be calibrated. Writing, inquiry and collaboration do not have item banks of this kind.
- **Data.** ASSISTments and the reading samples are not representative of their countries’ students. The reading instruments were developed by some of the authors.
- **Fairness.** Calibration and norms may not hold for children who speak another language at home. That needs differential item functioning analyses before use.

### 10.5 What would change our minds

The next step is a school trial, with the unit of randomization, outcomes and analysis fixed in advance. We propose three arms: a good fixed curriculum, *weakest goal first* with a syllabus as the goal list, and the same rule with goals set by the teacher. The primary outcome is unaided performance on new material at least four weeks after support ends; teacher time and completion are secondary. We commit to these readings:

1. If neither adaptive arm beats the *curriculum* on delayed unaided performance, the claim that the loop improves learning should be dropped for that domain.
2. If goals set by the teacher do no better than the syllabus, the teacher model adds burden without benefit and should be simplified.
3. If completion rises and delayed performance does not, the system has become the kind of recommender it was meant to replace.
4. If the lowest quarter of learners gains less than others, personalization is widening the gap, and scale is a reason to stop.

Large trials of personalized learning in schools have shown modest and uneven effects (Pane et al., 2017). We expect effects to be small, and the trial has to be planned for that.

## 11. Conclusion

Return to Aguo on a fourth evening. The next step waiting for her is a short story that stops before its end, and the question is what will happen next. It was chosen because she can nearly do it, and because her teacher wants her to learn to read what the page leaves out. She tries, takes one hint, and gets it. The system does not write *complete*. It writes *with one hint*, and it will ask again on Saturday, with a different story and no hint.

This evening is still a design. Whether many such evenings help children read better is a question for classrooms, and we have said what answer would change our minds. What the studies show so far is narrower and, we think, useful. How and when a problem was finished says more than that it was finished. An answer on a later day says almost twice as much as one on the same day. A passage or two cannot reveal a child’s best format. A fixed curriculum is hard to beat. And a simple rule that knows the goal and the learner can beat a complicated one, ours included.

Courses scaled content, feeds scaled choice, and chatbots scaled help. Confucius did something else for Zilu and Ran You: he knew where each of them stood, knew where each should go, and gave each a different next step. That is what remains to be scaled, and it will take teachers and machines together.

## Appendix A. Parameters

**Kernel.** $\tau_{\text{alone}}$ = .8, $\tau_{\text{help}}$ = .7, $\eta$ = 0, .7, 1.4 for no help, hint and full help; $\gamma$ = .9; $\kappa$ = .001; $\lambda$ = .15 while $\sigma$ > .3, otherwise 0; $\alpha$ = .05 and $\beta$ = .1, with all effort costs zero in the simulation; prior standard deviation of ability 1; practice memory +.9 after success alone, +.45 after success with help, 0 after failure, fading by 1% a day; ridge 1 for collaborative factors; form counts shrunk to the peer rate with weight 4; form tolerance $\epsilon$ = .03 by default and .08 in the simulation, where all three forms therefore counted as adequate and completion alone chose among them; $\rho$ = .3; checks after 3, 7, 14 and 30 days, at most two per session.

**Simulated world.** Three latent factors with total standard deviation .7 on the logit; policies see item factors with added noise (.3 of that size). Response to help is normal with mean 1.2 and standard deviation .4, at least .2. Form preference has standard deviation .8 on the logit of completion; reading while listening adds .07 to helped success. The logit of completion is .8 + preference + 2.0($P_H$ − .75). One completed attempt adds 1.6 $f$ to the logit of the practiced item (at most 6 in total; .6 of that for checks) and .0012 $f$ to ability, where $f$ is 1.6 $P_H(1 - P_0)$ for *support*, .9 $P_0$ for *success*, .5 for *flat*, .9 $(1 - P_0)$ for *struggle*, and .6 inside the zone or .06 outside it for *threshold*. Item gains fade by 1.2% a day.

## Author Note

Claude (Anthropic) assisted with programming, analysis, literature search, and drafting of this article. The authors are responsible for its content.